\documentclass[aps,prl,twocolumn,superscriptaddress,nofootinbib,amsmath,amssymb,floatfix]{revtex4-2}
\usepackage{graphicx,bm}
\usepackage[colorlinks=true,linkcolor=blue,citecolor=blue,urlcolor=blue]{hyperref}
\usepackage{xcolor}
\usepackage{orcidlink}

\newcommand{\Mp}{M_{\rm P}}

\newcommand{\Hc}{H_c}
\newcommand{\ks}{k_*}
\newcommand{\mc}{m_c}

\newcommand{\Ai}{\mathrm{Ai}}
\newcommand{\Bi}{\mathrm{Bi}}

\newcommand{\dd}{\mathrm d}

\definecolor{darkred}{RGB}{255,0,0}

\begin{document}

\title{Dark Matter from a Second-Order Phase Transition}

\author{Edward W. Kolb\orcidlink{0000-0002-7148-4052}}
\affiliation{Kavli Institute for Cosmological Physics, The University of Chicago, 5640 South Ellis Avenue, Chicago, IL 60637, U.S.A.}
\affiliation{Enrico Fermi Institute, The University of Chicago, 5640 South Ellis Avenue, Chicago, IL 60637, U.S.A.}

\author{Gio Leone \orcidlink{0000-0001-7328-7397}}
\affiliation{Kavli Institute for Cosmological Physics, The University of Chicago, 5640 South Ellis Avenue, Chicago, IL 60637, U.S.A.}
\affiliation{Enrico Fermi Institute, The University of Chicago, 5640 South Ellis Avenue, Chicago, IL 60637, U.S.A.}

\author{Sarunas Verner \orcidlink{0000-0003-4870-0826}}
\affiliation{Kavli Institute for Cosmological Physics, The University of Chicago, 5640 South Ellis Avenue, Chicago, IL 60637, U.S.A.}

\date{\today}

\begin{abstract}
{A stable dark matter scalar $\chi$ can obtain a mass from its coupling to a scalar field $\phi$ that undergoes a second-order thermal phase transition. If $\phi$ tracks its equilibrium minimum through the transition, the condensate contribution to the squared mass of $\chi$ switches on linearly at the critical temperature $T_c$, creating $\chi$ particles through non-adiabatic mass generation. The $\chi$ modes obey the Airy equation, and the yield is set by the momentum scale $k_*^3 = 2m_\chi^2H_c$, with $H_c$ the Hubble rate at $T_c$. For example, if $T_c\sim10^{12}\,\mathrm{GeV}$, this would account for dark matter with $m_\chi \sim 10^{8}\,\mathrm{GeV}$. Evolving $\phi$ numerically from a small displacement that survives reheating, we reproduce the observed dark matter abundance, with nearly $90\%$ produced in the first roll of $\phi$.}
\end{abstract}
\maketitle

\maketitle

\textbf{Introduction.}
It is well known that phase transitions in the early Universe can produce dark matter (e.g.,~\cite{Witten:1984rs}). At a first-order transition, expanding bubbles can filter particles from the plasma~\cite{Baker:2019ndr, Chway:2019kft}, and heavy particles can be produced as the bubble walls propagate or collide~\cite{Watkins:1991zt, Falkowski:2012fb, Azatov:2021ifm, Mansour:2023fwj, Shakya:2023kjf, Giudice:2024tcp}. A second-order phase transition proceeds without bubble nucleation. As the temperature of the plasma decreases, the minimum of the thermal potential moves continuously away from the origin~\cite{Dolan:1973qd,Weinberg:1974hy}. Can the field that drives the second-order phase transition and gives dark matter its mass also create the particles as it rolls toward this minimum? 

In this \textit{Letter} we show that it can.  We study the first roll of a scalar field $\phi$ that drives a second-order phase transition and gives a stable spectator field $\chi$ its vacuum mass. Particle production due to a nonadiabatic change in its mass has a long history~\cite{Parker:1969au, Kolb:2023ydq}. A monotonically increasing mass and the oscillations that follow were studied in Ref.~\cite{Traschen:1990sw}. Related nonperturbative effects occur during preheating~\cite{Kofman:1994rk, Felder:1998vq} and tachyonic symmetry breaking~\cite{Felder:2000hj,Felder:2001kt}. The dark matter produced from a single roll after hybrid inflation was computed in Ref.~\cite{Garcia-Bellido:2001dqy}. A study of particle production by bubble dynamics also considered a homogeneous second-order example in which the vacuum expectation value of the scalar grows smoothly~\cite{Shakya:2023kjf}. In this work, that evolution follows from the thermal potential and the plasma. Thermal transitions can also change the abundance of particles already present~\cite{Hui:1998dc,Heurtier:2019beu}, open freeze-in channels~\cite{Baker:2017zwx, Darme:2019wpd}, produce Goldstone modes through resonance~\cite{Nakayama:2021avl}, or set the dark matter field itself into motion~\cite{Ramazanov:2021eya}. A transition driven by the Hubble expansion can also populate a hidden sector~\cite{Redi:2022myr}.

When $\phi$ follows its equilibrium minimum, the condensate contribution to the squared mass of $\chi$ initially grows linearly in time, and the cooling rate of the Universe fixes its slope. For this linear increase, we derive the analytic form of the spectrum and its normalization in terms of Airy functions, including the effect of a thermal mass already present when the transition occurs. We then evolve $\phi$ and the $\chi$ modes through a smooth roll and the subsequent oscillations, and include freeze-in and entropy release in the full relic abundance computation. To our knowledge, this is the first explicit calculation showing that the first roll of a continuous thermal transition can create most of the observed dark matter from the vacuum.

\textbf{Setup.}
We consider a simple model with two real scalar fields: $\phi$, which drives the second-order phase transition,\footnote{For the measured Higgs and quark masses, the electroweak and QCD transitions in the early Universe are smooth crossovers, in which the plasma changes rapidly but smoothly without a sharp transition temperature, rather than true phase transitions~\cite{Kajantie:1996mn, Aoki:2006we,DOnofrio:2015gop}.} and the dark matter field $\chi$. The Lagrangian is given by
\begin{equation}
 \mathcal L_{\phi \chi} \; = \; \frac12(\partial\phi)^2+\frac12(\partial\chi)^2
 -\frac{\lambda}{4}\bigl(\phi^2-v^2\bigr)^2-\frac{g^2}{2}\phi^2\chi^2 \, ,
 \label{eq:L}
\end{equation}
where $\lambda > 0$ is the self-interaction of $\phi$, $v$ is its vacuum expectation value at zero temperature, and $g$ sets the interaction strength between the two scalars. Both cold vacua, $(\phi, \chi) = (\pm v, 0)$, leave the symmetry $\chi \rightarrow -\chi$ unbroken, so the dark matter field $\chi$ is stable. The vacuum masses of the two scalars at tree level are $m_\phi=\sqrt{2\lambda}\,v$ and $m_\chi=gv$.

After the Universe reheats, we take $\chi$ initially to be in its vacuum state. We first consider a thermal bath in which $\phi$ is thermalized ($\Gamma_{\phi} \gg H$) and $\chi$ remains out of equilibrium ($\Gamma_{\chi} \ll H$). To leading order in the high-temperature expansion, the potential of $\phi$ with thermal corrections is~\cite{Dolan:1973qd, Quiros:1999jp, Laine:2016hma}
\begin{equation}
  V(\phi,T) \; = \;\frac{c}{2}(T^2-T_c^2)\phi^2
            +\frac{\lambda}{4}\phi^4 \,,
  \qquad T_c^2 \; = \; \frac{\lambda v^2}{c} \,,
  \label{eq:VT}
\end{equation}
where $T_c$ is the critical temperature of the continuous phase transition and $c=\lambda/4+\sum_i c_i$. The term $\lambda/4$ comes from the thermal $\phi$ quanta, and the sum runs over the other relativistic bath species whose masses depend on $\phi$.\footnote{For species with mass $m_i^2(\phi)=m_{i,0}^2+\kappa_i\phi^2$ and $d_i$ degrees of freedom, $c_i=d_i\kappa_i/12$ for a boson and $d_i\kappa_i/24$ for a fermion. A thermal population of $\chi$ would contribute $g^2/12$.}

\begin{figure*}[ht!]
\centering\includegraphics[width=.98\textwidth]{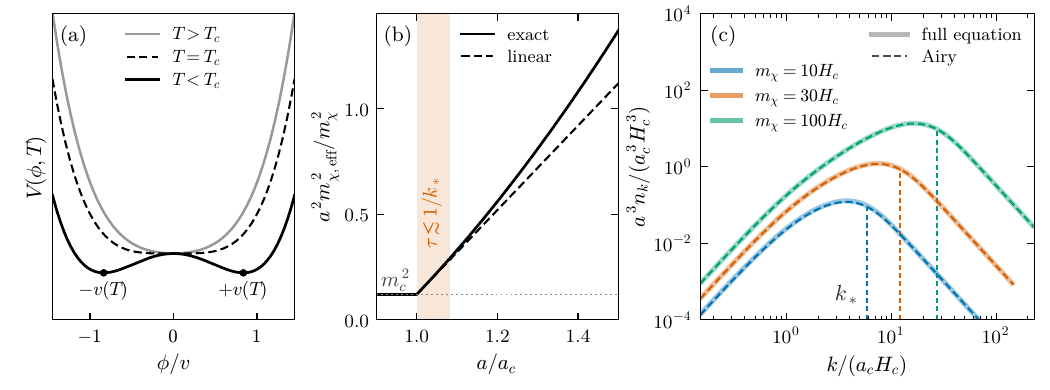}
\caption{Particle production as the Universe cools through $T_c$. (a)~The potential $V(\phi,T)$ above, at, and below the phase transition temperature $T_c$. Below $T_c$ the two minima sit at $\pm v(T)$. (b)~The conformal mass squared of $\chi$, $a^2m_{\chi,\rm eff}^2$, in units of $m_\chi^2$, from Eq.~\eqref{eq:omega} (solid) and its linear form, Eq.~\eqref{eq:ramp} (dashed). The thermal mass $m_c^2$ is shown for illustration, and the shaded region marks the production time $\tau\lesssim1/k_*$ for $m_\chi=30H_c$. (c)~The comoving number per logarithmic momentum interval, $a^3n_k=k^3|\beta_k|^2/(2\pi^2)$, in units of $a_c^3H_c^3$, from the full mode equation (solid) and the Airy solution, Eq.~\eqref{eq:airy} (dashed), for dark matter masses $m_\chi/H_c=10$, $30$, and $100$ at $m_c=H_c$. Dashed vertical lines mark $k_*$.}
\label{fig:mechanism}
\end{figure*}

In the $\phi$ sector, we assume a continuous phase transition and a reheating temperature after inflation above $T_c$.\footnote{A small Higgs portal $\phi^2 H^{\dagger}H$ is allowed but plays no role here.} Above $T_c$, the equilibrium minimum lies at $\phi = 0$. As the bath cools below $T_c$, two minima emerge at $\phi=\pm v(T)$ [Fig.~\ref{fig:mechanism}(a)], with
\begin{equation}
  v^2(T) \; = \; v^2\left(1-\frac{T^2}{T_c^2}\right)\Theta(T_c-T) \, .
  \label{eq:vT}
\end{equation}

For the analytic calculation, we write $\phi = \bar{\phi} + \delta \phi$ and assume that the local mean field $\bar{\phi}$ follows one of the equilibrium branches, so that $\bar\phi^2=v^2(T)$ away from the domain walls. Averaging the feeble portal interaction $g^2 \phi^2 \chi^2/2$ over short-wavelength fluctuations leads to $m^2_{\chi, \rm{eff}} = g^2 \left[\bar{\phi}^2 + \langle \delta \phi^2 \rangle _T \right]$.  For relativistic $\phi$ quanta in thermal equilibrium, $\langle\delta\phi^2\rangle_T\simeq T^2/12$~\cite{Laine:2016hma}, and Eq.~\eqref{eq:vT} gives
\begin{equation}
  m_{\chi,\mathrm{eff}}^2(T) \; \simeq \; g^2v^2\left(1-\frac{T^2}{T_c^2}\right)\Theta(T_c-T)
       +\frac{g^2T^2}{12} \, .
  \label{eq:mchi}
\end{equation}
The thermal term is already present above $T_c$. The condensate term turns on continuously and has the same value in domains of either sign. 

\textbf{Mode evolution.}
We follow the standard Bogoliubov treatment of particle production in an expanding background~\cite{Parker:1969au, Kolb:2023ydq}. Introducing $X=a\chi$, the Fourier modes of the rescaled field obey
\begin{equation}
 X_k''+\omega_k^2X_k \; = \; 0,\qquad
 \omega_k^2 \; = \; k^2+a^2m_{\chi,{\rm eff}}^2-\frac{a''}{a} \, ,
 \label{eq:mode}
\end{equation}
where primes denote derivatives with respect to conformal time $\eta$. In a radiation-dominated background, $a'' = 0$, so the last term vanishes. We set the scale factor at the phase transition to $a(T_c)=1$, so that $k$ corresponds to the physical momentum at the transition. It then follows that $a=1+H_c\tau$, where $H_c$ is the Hubble rate at $T_c$ and $\tau=\eta-\eta_c$. For constant $g_{*s}$, $a^2 T^2 = T_c^2$, and substituting Eq.~\eqref{eq:mchi} into Eq.~\eqref{eq:mode} gives 
\begin{equation}
 \omega_k^2 \; = \; k^2 + m_c^2 + m_{\chi}^2 \bigl(a^2-1\bigr)\Theta(a-1) \,,
 \label{eq:omega}
\end{equation}
where $m_c = g T_c/\sqrt{12}$ is the thermal mass of $\chi$ at $T_c$. The physical thermal mass redshifts as $1/a$, so its contribution to $\omega_k^2$ is constant and equal to $m_c^2$. As the $\phi$ condensate grows, it adds the time-dependent term $m_{\chi}^2\bigl(a^2-1\bigr)$ to $\omega_k^2$, which leads to nonadiabatic production of $\chi$ [Fig.~\ref{fig:mechanism}(b)].

Before the transition, the frequency is constant, with $\omega_{k,0} = \sqrt{k^2+m_c^2}$. The positive-frequency mode that defines the initial vacuum is therefore
\begin{equation}
 X_k^{\rm in}(\tau) \; = \; \frac{e^{-i\omega_{k,0}\tau}}{\sqrt{2\omega_{k,0}}} \,,
 \qquad \tau<0 \,,
 \label{eq:airyin}
\end{equation}
satisfying normalization $X_kX_k^{*\prime}-X_k'X_k^*=i$. At late times, the evolution becomes adiabatic again, with $|\omega_k'|/\omega_k^2\ll1$, and the evolved in-mode can be expanded in terms of the positive- and negative-frequency adiabatic modes, $X_k^{\rm in}=\alpha_kX_k^{\rm out}+\beta_kX_k^{{\rm out}*}$, where $X_k^{\rm out}\to e^{-i \int \omega_k \dd\eta}/\sqrt{2\omega_k}$ and $|\alpha_k|^2-|\beta_k|^2=1$. The late-time occupation of mode $k$ is then given by
\begin{equation}
 |\beta_k|^2 \; = \; \frac{|X_k'|^2+\omega_k^2|X_k|^2}{2\omega_k}-\frac12 \,,
 \label{eq:beta}
\end{equation}
where $X_k$ is the solution of Eq.~\eqref{eq:mode} that equals $X_k^{\rm in}$ for $\tau<0$. The comoving number density is
\begin{equation}
 a^3n_\chi =  \int_0^{\infty} \frac{dk}{k} a^3 n_k \, , \quad {\rm{with}} \quad a^3 n_k \; = \; \frac{k^3}{2\pi^2} |\beta_k|^2 \, .
 \label{eq:n}
\end{equation}

The dominant production of dark matter occurs shortly after the onset during the first roll of $\phi$, when $a^2-1\simeq2\Hc\tau$. The frequency squared then increases linearly, with
\begin{equation}
 \omega_k^2\simeq k^2+\mc^2+\ks^3\,\tau\,\Theta(\tau)\,,\qquad
 \ks^3\equiv2m_\chi^2\Hc \, ,
 \label{eq:ramp}
\end{equation}
which holds when $\ks\gg\Hc$ or $m_\chi\gg\Hc$, and the scale factor varies little over the production time $k_*^{-1}$. Just after the thermal transition begins, the adiabaticity parameter jumps to 
\begin{equation}
 \left.\frac{|\omega_k'|}{\omega_k^2}\right|_{0^+}
 =\frac{k_*^3}{2(k^2+m_c^2)^{3/2}} .
 \label{eq:adiabatic}
\end{equation}
Modes with $k\lesssim k_*$ are therefore significantly excited when the thermal gap is small, with $m_c\lesssim k_*$.

\begin{figure*}[ht!]
 \centering
 \includegraphics[width=\textwidth]{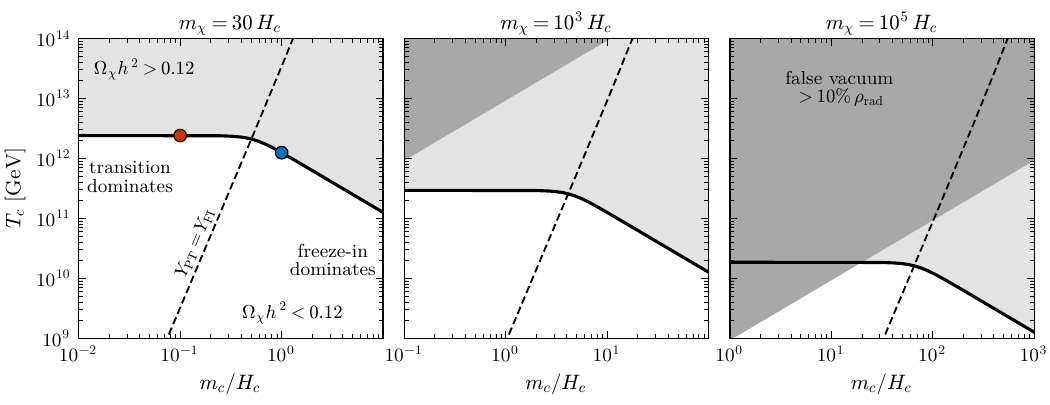}
 \caption{Dark matter abundance from the phase transition and from freeze-in for $m_\chi/H_c=30$, $10^3$, and $10^5$ (left to right), with $\lambda=g^2$ and $g_*=g_{*s}=106.75$. Solid curves give $\Omega_{\rm PT}h^2+\Omega_{\rm FI}h^2=0.12$ from Eqs.~\eqref{eq:abundance} and~\eqref{eq:freezein}. The dashed curves show $Y_{\rm PT}=Y_{\rm FI}$, and the transition dominates to their left. Dark matter is overabundant in the light gray region. In the dark gray region, the false-vacuum energy $\lambda v^4/4$ is more than $10\%$ of the radiation density at $T_c$, so radiation-dominated expansion is no longer a good approximation. The red and blue points, at $m_c/H_c=0.1$ and $1$, both give the observed abundance.}
 \label{fig:parameter}
\end{figure*}

For each mode, we introduce $u=(k^2+m_c^2)/k_*^2$ and $z=u+k_*\tau$. Then for $\tau>0$, $\omega_k^2=k_*^2z$, and the mode equation~(\ref{eq:mode}) becomes $d^2X_k/dz^2+zX_k=0$. The solution that approaches a positive-frequency adiabatic mode at late times is given in terms of Airy functions
\begin{equation}
 X_k^{\rm out}(\tau)=\sqrt{\frac{\pi}{2k_*}}\,
 \bigl[\Bi(-z)-i\Ai(-z)\bigr] \,.
 \label{eq:airyout}
\end{equation}
For $\tau>0$, we use $X_k^{\rm in}=\alpha_k X_k^{\rm out}+\beta_k X_k^{\rm out*}$ and $|\alpha_k|^2-|\beta_k|^2=1$. Since both modes satisfy the Wronskian condition $XX^{*\prime}-X'X^*=i$, this leads to $\beta_k=i\bigl(X_k^{\rm in}X_k^{\rm out\prime}-X_k^{\rm in\prime}X_k^{\rm out}\bigr)$. Because $\beta_k$ is constant, we can evaluate it at $\tau=0$, where $z=u$, and $X_k^{\rm in}$ is given by Eq.~\eqref{eq:airyin}. Using $\Ai\,\Bi'-\Ai'\,\Bi=1/\pi$, we obtain
\begin{equation}
 |\beta_k|^2=\mathcal N(u)
 =\frac{\pi}{4\sqrt{u}}\!
 \left[\Ai'^2+\Bi'^2+u\bigl(\Ai^2+\Bi^2\bigr)\right]-\frac12 ,
 \label{eq:airy}
\end{equation}
where $\Ai$, $\Bi$, and their derivatives are evaluated at $-u$. The solution is exact for a condensate contribution $k_*^3\tau$ to $\omega_k^2$ after the phase transition. In the UV limit, Eq.~\eqref{eq:airy} gives $|\beta_k|^2\simeq k_*^6/[64(k^2+m_c^2)^3]$ (see Sec.~\ref{sec:yield} of the Supplemental Material). Thus, the comoving number density in Eq.~\eqref{eq:n} is UV-finite.\footnote{The large-k tail comes from the kink in the condensate contribution to $a^2 m^2_{\chi,\rm eff}$. Its shape depends on how the onset is rounded (see Supplemental Material).} The same Airy problem arises when the frequency squared of a quantum oscillator increases at a constant rate~\cite{Polkovnikov:2007xy}, and for a conformally coupled massive scalar in a universe dominated by a stiff fluid, where $a^2\propto\eta$~\cite{Mamaev:1976zb, Lankinen:2016ile}. Unlike in tachyonic preheating, where the mass squared falls through zero and long-wavelength modes grow~\cite{Asaka:2001ez, Copeland:2002ku}, here it increases, with a slope set by the cooling rate of the plasma, $dT/dt=-HT$, which leads to $k_*^3=2m_\chi^2H_c$ in Eq.~\eqref{eq:ramp}.

Introducing $r=m_c/k_*$ and using $u$ as the integration variable in Eq.~\eqref{eq:n}, we find
\begin{equation}
 a^3n_\chi=k_*^3 C(r),\qquad
 C(r)=\frac{1}{4\pi^2}\int_{r^2}^\infty du\,
       \sqrt{u-r^2}\,\mathcal N(u).
 \label{eq:number}
\end{equation}
For zero thermal gap, the integral gives $C(0)=1/(48\sqrt{3}\,\pi^2)$ (see Sec.~\ref{sec:yield} of the Supplemental Material)). The function $C(r)$ decreases monotonically and approaches $C(r) \simeq r^{-3}/(2048\pi)$ in the large gap limit $r \gg 1$. Thus, the thermal gap generally suppresses the particle production. For example, when $r=0.3$, $0.5$, and $1$, the ratios $C(r)/C(0)$ are $0.63$, $0.39$, and $0.11$, respectively. If the $\phi$ quanta alone supply the thermal mass, $c=\lambda/4$ fixes $T_c=2v$ at this order, and hence $m_c=m_\chi/\sqrt{3}$. For example, $m_\chi=30H_c$ then requires $m_c=17.3H_c$. Other thermal bath particles that contribute to $c$ would change this mass ratio. In general, the condition for negligible thermal gap suppression is 
\begin{equation}
    \label{eq:gap}
    r = \frac{g}{\sqrt{12}}\left(\frac{T_c}{2cH_c}\frac{\lambda}{g^2}\right)^{1/3}\ll 1.
\end{equation}
Since $m_\chi^2 = (g^2/\lambda) c T_c^2$, decreasing $g$ at fixed $g^2/\lambda$, $c$, and $T_c$ thus leaves the generated mass unchanged while suppressing the thermal gap and thermal freeze-in. This limit is constrained by radiation domination, since the false-vacuum energy increases as $g^{-2}$ along this trajectory.

Fig.~\ref{fig:mechanism}(c) compares the Airy solution, Eq.~\eqref{eq:airy}, with a fully numerical solution of Eq.~\eqref{eq:omega}, which keeps the full $a^2-1$ term. For $m_\chi/H_c=10$, $30$, and $100$ at $m_c=H_c$, the two agree within $5\%$, and the agreement improves as $k_*/H_c$ grows. 

\textbf{Relic abundance from phase transition.}
With $a(T_c)=1$ and assuming conserved comoving entropy, we have $a^3s=s_c$, where $s_c=(2\pi^2/45)g_{*s}(T_c)T_c^3$. Eq.~\eqref{eq:number} then gives the dark matter yield from the phase transition,
\begin{equation}
 Y_{\rm PT}\equiv\frac{n_{\chi,\rm PT}}{s}
 =\frac{k_*^3}{s_c}C(r)
 =\frac{2m_\chi^2H_c}{s_c}C(r) \,.
 \label{eq:yieldPT}
\end{equation}
For $m_\chi \gg H_c$, the characteristic production scale satisfies $H_c \ll k_* \ll m_{\chi}$. Although particle production is driven by cosmological cooling, it can occur on sub-Hubble timescales, populating a phase space parametrically larger than $H_c^3$. 

When $\chi$ becomes nonrelativistic, its energy density per unit entropy is given by $m_\chi Y_{\rm PT}$. Using the observational value $\rho_{\rm DM}/s_0\simeq0.44\,\mathrm{eV}$~\cite{Planck:2018vyg} and assuming that $g_{*s}=g_*$, 
\begin{align}
 \Omega_{\rm PT}h^2 &\simeq 0.12\,\frac{C(r)}{C(0)}
 \left(\frac{106.75}{g_*(T_c)}\right)^{1/2} \nonumber\\
 &\quad\times
 \left(\frac{m_\chi}{1.8\times10^8\,\mathrm{GeV}}\right)^3
 \left(\frac{10^{12}\,\mathrm{GeV}}{T_c}\right).
 \label{eq:abundance}
\end{align}

\textbf{Relic abundance from freeze-in.}
The same portal also produces $\chi$ by freeze-in, $\delta\phi\,\delta\phi\to\chi\chi$~\cite{McDonald:2001vt, Hall:2009bx}. Below $T_c$, expanding $\phi$ about $v(T)$ yields the trilinear coupling $g^2v(T)\,\delta\phi\,\chi^2$. The fluctuations then have mass $m_{\delta\phi}^2=2\lambda v^2(T)$, while $m_{\chi,\mathrm{eff}}^2\geq g^2v^2(T)$, so the decay $\delta\phi\to\chi\chi$ is forbidden as long as $\lambda\leq2g^2$. We take $\lambda=g^2$ in Fig.~\ref{fig:parameter}. For $m_\chi\ll T_c$, and with the $\phi$ quanta in thermal equilibrium, most of the scattering happens near $T_{\rm FI}\sim m_\chi$. The full tree-level cross section, with both contact and exchange diagrams, and Maxwell--Boltzmann statistics~\cite{Lebedev:2019ton, Gondolo:1990dk} give
\begin{equation}
 \Omega_{\rm FI}h^2\simeq 0.12
 \left(\frac{106.75}{g_*(T_{\rm FI})}\right)^{3/2}
 \left(\frac{g}{6.1\times10^{-6}}\right)^4 .
 \label{eq:freezein}
\end{equation}
We give the full tree-level cross section and derive the normalization in Sec.~\ref{sec:freezein} of the Supplemental Material. For constant relativistic degrees of freedom and fixed dimensionless couplings, Eq.~\eqref{eq:freezein} is independent of $T_c$. However, $\Omega_{\rm PT}\propto T_c^2 C(r)$, with $r\propto T_c^{-1/3}$. Thus, in the gapless limit, $\Omega_{\rm PT}/\Omega_{\rm FI}\propto T_c^2$, favoring production from the phase transition over freeze-in at higher critical temperatures.

The condensate produces $\chi$ near $T_c$, and scattering produces it later, near $T_{\rm FI}$. Neglecting inverse reactions, the total relic density is given by $\Omega_\chi h^2=\Omega_{\rm PT}h^2+\Omega_{\rm FI}h^2$. Fig.~\ref{fig:parameter} shows where each one dominates. For $m_\chi=30H_c$, the red and blue points, at $m_c/H_c=0.1$ and $1$, both reproduce the observed abundance. At the red point, the phase transition provides $99.9\%$ of the relic abundance, whereas at the blue point it supplies only $3.5\%$ and freeze-in dominates. On the $m_\chi/H_c=10^5$ contour in the right panel, the sharp-onset calculation gives a transition contribution of $90\%$ at $T_c\simeq1.8\times10^{10}\,\mathrm{GeV}$ and $m_\chi \simeq 4.6 \times 10^7\,\mathrm{GeV}$. In the figure, we assume that the $\phi$ quanta stay thermalized down to $T_{\rm FI}$. This is the least favorable case for the transition, because thermal $\phi$ quanta give $\chi$ a thermal mass and also enhance freeze-in. In the right panel, $m_\chi$ exceeds $T_c$ above $T_c\simeq7.1\times10^{12}\,\mathrm{GeV}$, so Eq.~\eqref{eq:freezein} is only an estimate there.

So far we have assumed that $\phi$ follows its equilibrium minimum and that $v^2(T)$ switches on with a kink at $T_c$. This is an idealization which allowed us to find a fully analytical solution in terms of Airy functions. Rounding the onset over the production interval $|\tau| \lesssim \Delta \tau$ with $k_*\Delta\tau=1$ lowers the dark matter yield of Eq.~\eqref{eq:omega} by about $40\%$ for zero thermal gap (see Sec.~\ref{sec:kink} of the Supplemental Material)). Very little of this loss comes from high momenta, since only about $3\%$ of the sharp-onset yield lies above $2k_*$. Instead, smoothing reduces production near the peak of the spectrum, $k\lesssim k_*$, where most of the particles are made. Because the size of this effect depends on how the onset is smoothed, we next compute the roll directly.

\textbf{Field evolution through the transition.}
The analytic calculation assumes that $\phi$ always sits at its minimum, so that $v^2(T)$ starts to grow abruptly at $T_c$, with a kink in its slope. In a more realistic scenario, the field needs time to respond to the phase transition. Just below $T_c$, the curvature at the origin becomes negative, $V''(0,T)\simeq-2\lambda v^2H_c(t-t_c)$, where $t_c$ is the time at which $T=T_c$. Balancing $\ddot{\bar\phi}$ against $|V''|\,\bar\phi$ gives a growth time $t_\phi\sim(2\lambda v^2H_c)^{-1/3}$~\cite{Nakayama:2021avl}, which implies $k_*t_\phi\sim(g^2/\lambda)^{1/3}$. Since closing the decay $\delta \phi\to\chi\chi$ requires $\lambda\leq2g^2$, $k_*t_\phi$ is at least of order one, so the field cannot respond faster than particles are produced. It therefore cannot follow the kink in Eq.~\eqref{eq:vT}, and we follow its evolution explicitly.

\begin{figure}[t!]
 \centering
 \includegraphics[width=0.95\columnwidth]{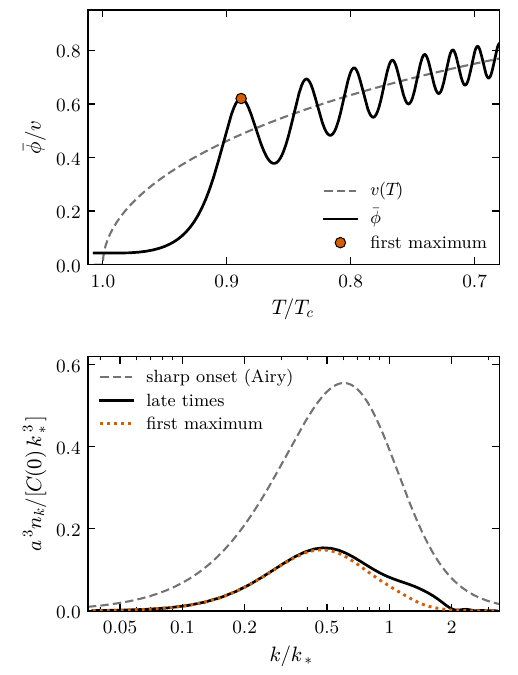}
 \caption{Particle production during the roll of $\phi$. Top: the field  $\bar\phi$ (solid) and its equilibrium minimum $v(T)$ (dashed) as the plasma cools from left to right and the dot marks the first maximum. Bottom: comoving number per  logarithmic momentum interval $a^3n_k$ in units of $C(0)k_*^3$, so that the area under the sharp onset Airy spectrum (dashed) is unity. The dotted curve is  evaluated at the first maximum and the solid curve at late times, after the oscillations, and their areas are $0.22$ and $0.25$.}
 \label{fig:plasma}
\end{figure}

Fig.~\ref{fig:plasma} illustrates an example with $T_c\simeq10^{12}\,\mathrm{GeV}$, $m_\chi\simeq3\times10^8\,\mathrm{GeV}$, and $\lambda=0.30g^2$, for which $k_*t_\phi\sim1.5$. The thermal mass of $\phi$ comes from the bath species in Eq.~\eqref{eq:VT} whose masses depend on $\phi$, and we give a concrete realization in Sec.~\ref{sec:plasma} of the Supplemental Material. The population of $\phi$ quanta stays small during the roll. As $\bar\phi$ evolves, the masses of the bath particles change, and their populations take time to adjust, which damps the motion of $\bar\phi$~\cite{Banerjee:2025qyg}. We include this force and Hubble friction when evolving the field.

As shown in the top panel of Fig.~\ref{fig:plasma}, the field lags behind its moving minimum, overshoots it, and continues to oscillate about it without crossing the origin. In our example, the comoving number at the first maximum is given by $0.220\,C(0)k_*^3$ (for a second-order adiabatic basis), and at late  times it reaches the value of $0.249\,C(0)k_*^3$, as shown in the bottom panel of Fig.~\ref{fig:plasma}. This corresponds to about a quarter of the sharp onset yield described by the Airy functions. The comparison is only indicative, because the roll here is smooth and delayed, and because the initial displacement of $\phi$ already gives $\chi$ a mass $g|\bar\phi|$ at reheating. To isolate the later oscillations, we instead begin with $\chi$ in its adiabatic vacuum at the first maximum and evolve it along the same trajectory. This recovers only about $10\%$ of the final number. Together with the spectra in Fig.~\ref{fig:plasma}, this test shows that most of the particles are made during the first roll, while $\chi$ is still light.

If we include the freeze-in contribution and the subsequent entropy release, this example gives $\Omega_\chi h^2\simeq0.12$, where almost $90\%$ of the yield comes from the dark matter population present at the first maximum. Fixing the masses and couplings, and varying the reheating temperature and the initial displacement of the field changes the relic abundance, but this fraction remains within a few percent of $90\%$ in all the examples that we tested. The observed relic abundance is then reproduced when the reheating temperature is close to $T_c$.

Above $T_c$, the potential has a minimum at $\phi=0$, so a displaced field would eventually relax back to the origin. In our example, we assume that reheating occurs just above $T_c$, so the field would not have enough time to do so, and it would be initially displaced when the phase transition begins. Afterward, it would roll toward the minimum on the same side. On the scales that we tested, the fluctuations remain small compared to $|\bar\phi|$ throughout the first roll, consistent with the region ending up in the same vacuum. If reheating erased the initial displacement, then there would not be a preference for a vacuum, and different regions could fall into opposite vacua~\cite{Kibble:1976sj}. Because the $Z_2$ symmetry is exact, the domain walls between these regions would be stable, and at such high scales a persistent network would eventually dominate the energy density~\cite{Zeldovich:1974uw}. The relic abundance would then depend on how the walls disappear. A complex scalar field $\Phi$ with a global $U(1)$ symmetry avoids this problem. The dark matter couples only to $|\Phi|^2$, so the radial roll would produce $\chi$ just as before, but the transition would form cosmic strings rather than walls, and their network must satisfy cosmological bounds at this scale~\cite{Chang:2021afa}.

\textbf{Conclusions and outlook.}
We have shown that a second order thermal phase transition can produce dark matter as the universe cools down. When the field $\phi$ tracks its equilibrium minimum, the dark matter yield is set by the momentum scale $k_*^3=2m_\chi^2H_c$. The Airy solution gives the spectrum for the linear increase in mass squared of dark matter $m_{\chi}^2$, and the ratio $m_c/k_*$ determines how strongly the initial thermal mass suppresses this production. The onset matters even for the modes that contribute the most to the particle production. In our example with fixed thermal mass, rounding the onset over one production time lowers the yield by about $40\%$.

A compelling feature of this mechanism is that the feeble portal coupling does not necessarily imply a small dark matter mass or a suppressed abundance. Weakening the portal coupling can lower the thermal gap, minimizing suppression, while simultaneously suppressing freeze-in. A high symmetry-breaking scale $v$ can give a large dark matter mass $m_\chi=gv$ even for a feeble portal coupling.  Furthermore, since the spectator is produced while acquiring a mass, it is not subject to the Boltzmann suppression associated with thermal production. This opens the possibility of producing feebly-coupled massive particles with a final mass well-exceeding the temperature of the thermal plasma.

The first roll of $\phi$ can still account for most of the dark matter. In our example, $\chi$ is lightest as the roll begins. The field $\phi$ subsequently oscillates about its moving minimum without returning to the origin, so $\chi$ remains massive and these later oscillations produce few additional particles. After including freeze-in and entropy release, we find $\Omega_\chi h^2\simeq0.12$. The population present at the first maximum of $\phi$ accounts for nearly $90\%$ of this abundance. The same thermal transition can therefore give $\chi$ its mass and account for its relic abundance.

\begin{acknowledgments}
{\textit{ \bf Acknowledgments.}}  This work was supported by the Kavli Institute for Cosmological Physics at the University of Chicago.
\end{acknowledgments}

\addcontentsline{toc}{section}{References}
\bibliography{references} 

\clearpage
\onecolumngrid
\begin{center}
   \textbf{\large SUPPLEMENTAL MATERIAL \\[.2cm] ``Dark Matter from a Second-Order Phase Transition''}\\[.2cm]
  \vspace{0.05in}
  {Edward W. Kolb, Gio Leone, and Sarunas Verner}
\end{center}

\setcounter{equation}{0}
\setcounter{figure}{0}
\setcounter{table}{0}
\setcounter{section}{0}
\setcounter{subsection}{0}
\setcounter{page}{1}

\setcounter{secnumdepth}{2}

\renewcommand{\theequation}{S\arabic{equation}}
\renewcommand{\thefigure}{S\arabic{figure}}
\renewcommand{\thetable}{S\arabic{table}}

\renewcommand{\thesection}{\arabic{section}}
\renewcommand{\thesubsection}{\Alph{subsection}}

\onecolumngrid

In this Supplemental Material, we provide the full derivation of the results used in the Letter.  In Section~\ref{sec:yield}, we evaluate $C(0)$ in closed form and derive the large gap limit of $C(r)$. Section~\ref{sec:freezein} gives the freeze-in contribution from scattering of thermal $\phi$ quanta. Section~\ref{sec:kink} shows how rounding the onset of the transition affects the dark matter yield, and in Section~\ref{sec:plasma}, we specify the thermal bath and initial conditions used in Fig.~\ref{fig:plasma} of the Letter and describe how we compute the relic abundance. Throughout, $\Mp$ is the reduced Planck mass, $\tau=\eta-\eta_c$, and primes on mode functions denote derivatives with respect to conformal time.

\section{Normalization of the Airy spectrum}
\label{sec:yield}
For zero thermal gap, $m_c=0$, the integral in Eq.~\eqref{eq:number} of the Letter can be evaluated in closed form. We define $A=\Ai(-u)$, $B=\Bi(-u)$, $S=A^2+B^2$, and $E=\dot A^2+\dot B^2+uS$, where dots in this section denote derivatives with respect to $u$. Eq.~\eqref{eq:airy} gives $\sqrt{u}\,\mathcal N(u)=\pi E/4-\sqrt{u}/2$. Using the Airy equation, $\ddot A=-uA$ and $\ddot B=-uB$, we find $\dot E=S$ and $\ddot S=2(\dot A^2+\dot B^2)-2uS$, so that $d(2uE+\dot S/2)/du=3E$. The integrand is therefore a total derivative,
\begin{equation}
\sqrt{u}\,\mathcal N(u)
=\frac{d}{du}\left[
\frac{\pi}{12}\left(2uE+\frac{\dot S}{2}\right)
-\frac{u^{3/2}}{3}\right],
\end{equation}
and
\begin{equation}
C(0)=\frac{1}{48\pi}
\left[2uE+\frac{\dot S}{2}
-\frac{4u^{3/2}}{\pi}\right]_0^\infty .
\end{equation}
For large $u$, the quantity in brackets decreases as $-1/(8\pi u^{3/2})$, so the upper limit vanishes. At $u=0$, only the term $\dot S/2$ remains. Using $\Bi(0)=\sqrt{3}\Ai(0)$, $\Bi'(0)=-\sqrt{3}\Ai'(0)$, and $\Gamma(\tfrac13)\Gamma(\tfrac23)=2\pi/\sqrt{3}$, we find $\dot S(0)/2=2\Ai(0)\Ai'(0)=-1/(\sqrt{3}\pi)$, and hence
\begin{equation}
C(0)=\frac{1}{48\sqrt{3}\,\pi^2}
\simeq1.22\times10^{-3}.
\label{eq:C0}
\end{equation}

For $\omega_{k,0}\gg k_*$, the leading contribution to particle production comes from the discontinuity in $\omega_k'$ at $\tau=0$. From Eq.~\eqref{eq:ramp} of the Letter, $\omega_k'$ jumps from zero to $k_*^3/(2\omega_{k,0})$, and the first-order adiabatic approximation gives
\begin{equation}
|\beta_k|^2\simeq
\frac{k_*^6}{64\omega_{k,0}^6}
=\frac{k_*^6}{64(k^2+m_c^2)^3}
=\frac{1}{64u^3}.
\label{eq:UV}
\end{equation}
For $r\gg1$, every mode has $u\geq r^2\gg1$, and Eq.~\eqref{eq:UV} applies throughout the integration range. Substituting $u=r^2s$ into Eq.~\eqref{eq:number}, we find
\begin{equation}
C(r)\simeq\frac{1}{256\pi^2r^3}
\int_1^\infty ds\,\frac{\sqrt{s-1}}{s^3}
=\frac{1}{256\pi^2r^3}\frac{\pi}{8}
=\frac{1}{2048\pi r^3}.
\label{eq:largegap}
\end{equation}
For zero thermal gap

\section{Freeze-in from thermal scattering}
\label{sec:freezein}
Figure~\ref{fig:parameter} of the Letter assumes that the $\phi$ quanta, $\delta=\phi-\bar\phi$, remain in thermal equilibrium down to temperatures $T\sim m_\chi\ll T_c$. Freeze-in then happens in the broken phase, with $\bar\phi\simeq v$, $m_\chi=gv$, and $m_\delta^2=2\lambda v^2$. For $\lambda\leq 2g^2$, the decay channel $\delta\to\chi\chi$ is closed, and $\chi$ is produced by $\delta\delta\to\chi\chi$.

Expanding the potential in Eq.~\eqref{eq:L} about $\phi=v$ gives the interactions $\lambda v\,\delta^3+g^2v\,\delta\chi^2 +\tfrac12g^2\delta^2\chi^2$. The contact term, the $s$-channel $\delta$ exchange, and the $t$- and $u$-channel $\chi$ exchanges give the tree-level amplitude and cross section
\begin{equation}
\mathcal M=-\Bigg[2g^2+\frac{12\lambda g^2v^2}{s-m_\delta^2}
+4g^4v^2\Bigg(\frac{1}{t-m_\chi^2}
+\frac{1}{u-m_\chi^2}\Bigg)\Bigg],
\qquad
\sigma(s)=\frac{p_f}{p_i}\int_{-1}^{1}d\cos\theta\,
\frac{|\mathcal M|^2}{64\pi s},
\label{eq:scattering}
\end{equation}
where $p_i$ and $p_f$ are the initial and final center-of-mass momenta, respectively, and $\sigma$ includes the symmetry factor $1/2$ for the two identical $\chi$ particles.

Each reaction produces two $\chi$ particles, which cancels the factor $1/2$ for identical initial particles, so that $\dot n_\chi+3Hn_\chi = n_\delta^2 \langle\sigma v_{\rm rel}\rangle$. Assuming Maxwell--Boltzmann statistics~\cite{Gondolo:1990dk},
we have
\begin{equation}
n_\delta^2\langle\sigma v_{\rm rel}\rangle
=\frac{T}{32\pi^4}\int_{4m_\delta^2}^\infty ds\,
\sigma(s)(s-4m_\delta^2)\sqrt{s}\,
K_1\!\left(\frac{\sqrt{s}}{T}\right).
\end{equation}
Dividing by the entropy density $s=(2\pi^2/45)g_{*s}T^3$ and using $H=(\pi^2g_*/90)^{1/2}T^2/\Mp$, the yield obeys
\begin{equation}
\frac{dY_{\rm FI}}{dT}
=-\frac{135\sqrt{10}}{2\pi^3}\,
\frac{\Mp}{g_{*s}g_*^{1/2}}\,
\frac{n_\delta^2\langle\sigma v_{\rm rel}\rangle}{T^6}.
\end{equation}
For $m_\chi,m_\delta\ll T_c$, we can extend the temperature integral to infinity. Using $\int_0^\infty dT\,T^{-5}K_1(\sqrt{s}/T)=3\pi/(2s^2)$ and taking $\lambda=g^2$ and $g_{*s}=g_*$, as in Fig.~\ref{fig:parameter} of the Letter, we find
\begin{equation}
m_\chi Y_{\rm FI}
=\frac{405\sqrt{10}}{128\pi^6}\,
\frac{g^4\Mp}{g_*^{3/2}}
\int_8^\infty dw\,
\frac{(w-8)\hat\sigma(w)}{w^{3/2}},
\label{eq:FI}
\end{equation}
where $w=s/m_\chi^2$ and $\hat\sigma(w)=m_\chi^2\sigma(s)/g^4$. The lower limit of integration corresponds to the $\delta\delta$ threshold, since $m_\delta^2=2m_\chi^2$.

Evaluating the integral numerically, we obtain
\begin{equation}
\int_8^\infty dw\,
\frac{(w-8)\hat\sigma(w)}{w^{3/2}}
\simeq 0.01360.
\end{equation}
Using $\Mp=2.435\times10^{18}\,\mathrm{GeV}$ and $\rho_{\rm DM}/s_0\simeq0.437\,\mathrm{eV}$ for $\Omega_{\rm DM}h^2=0.12$~\cite{Planck:2018vyg},
we find
\begin{equation}
\Omega_{\rm FI}h^2
=0.12\,\frac{m_\chi Y_{\rm FI}}{0.437\,\mathrm{eV}}
\simeq0.12
\left(\frac{106.75}{g_*}\right)^{3/2}
\left(\frac{g}{6.12\times10^{-6}}\right)^4,
\end{equation}
which gives Eq.~\eqref{eq:freezein} of the Letter.

\section{Rounding the transition}
\label{sec:kink}
\begin{figure}[h!]
    \centering
    \includegraphics[width=0.85\linewidth]{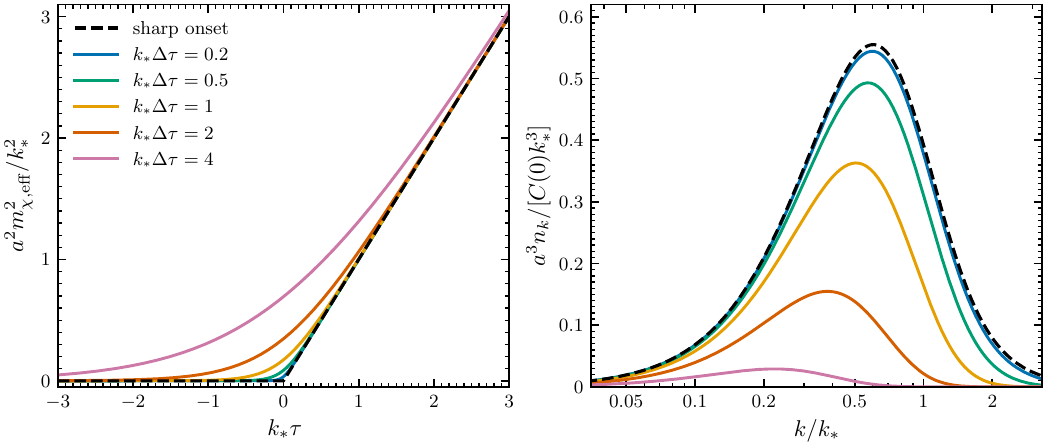}
    \caption{Sensitivity to transition sharpness. Left: The conformal mass squared for different rounding half-widths $\Delta\tau$, using Eq.~\eqref{eq:smooth}. Right: The corresponding late-time spectra for zero thermal gap ($m_c / k_*=0$). The black dashed curves denote the sharp-onset result. Rounding the onset with $k_*\Delta\tau=1$ reduces the comoving yield by approximately $40\%$.}
    \label{fig:smoothing}
\end{figure}

To test the idealization that $v^2(T)$ switches on with a kink at $T_c$, we round the kink over the production interval $|\tau| \lesssim \Delta \tau$. We replace the step function governing the slope of the conformal mass squared by the smooth profile
\begin{equation}
    S_{\Delta \tau}(\tau) \equiv \frac12 \left[1 + \tanh{\frac{2\tau}{\Delta \tau}} \right] 
    = \left[1+\exp{\left( -4\tau/\Delta\tau \right)} \right]^{-1}.
    \label{eq:smooth}
\end{equation}
The frequency $\omega_k$ satisfies
\begin{equation}
    \frac{d \omega_k^2 }{d \tau} = k_*^3 S_{\Delta \tau},
\end{equation}
with $\omega^2_k(-\infty) = k^2 + m_c^2$. Integrating, we obtain
\begin{equation}
    \omega^2_k = k^2 +m_c^2 + \frac{k_*^3 \Delta \tau}{4} \ln\left[1+\exp \left( 4\tau/\Delta \tau \right) \right].
\end{equation} In the limit where $k_*\Delta \tau \ll 1$, the rounding timescale $\Delta \tau$ becomes much shorter than the characteristic production timescale $1/k_*$, recovering the sharp-onset result as seen in Fig.~\ref{fig:smoothing}. 

\section{Field evolution and relic abundance}
\label{sec:plasma}
\noindent\textit{Thermal bath.}
In the example of Fig.~\ref{fig:plasma}, the thermal mass of $\phi$ arises from heavy leptons. We consider three Dirac leptons $Q_i$ and two Dirac leptons $E_{1,2}$, all color and weak singlets with hypercharge $-1$, that couple to $\phi$ through
\begin{equation}
\mathcal L\supset
-\Big(y_Q\,\phi\sum_{i=1}^3\bar Q_{iL}Q_{iR}
+\mathrm{h.c.}\Big)
-M\big(\bar E_1E_1+\bar E_2E_2\big)
-y_D\,\phi\big(\bar E_1E_2+\bar E_2E_1\big).
\label{app:bath}
\end{equation}
The mass eigenstates $E_\pm=(E_1\pm E_2)/\sqrt{2}$ have masses $M\pm y_D\bar\phi$. The $Z_2$ symmetry acts as $\phi\to-\phi$, $Q_{iL}\to-Q_{iL}$, and $E_2\to-E_2$, exchanging $E_+$ and $E_-$. The leptons decay through Yukawa couplings $\epsilon=3\times10^{-3}$ to Standard Model lepton and Higgs doublets, with equal couplings for $E_+$ and $E_-$.

Our example in the Letter has $T_c=9.82\times10^{11}$~GeV, $m_\chi=200H_c$, $g=1.50\times10^{-7}$, $\lambda=0.30g^2$, $y_Q\simeq2.31\times10^{-4}$, and $y_D=5.0\times10^{-5}$. With $g_*=g_{*s}=124.25$, this gives $v=1.95\times10^{15}$~GeV. We set $M-y_Dv=10^5$~GeV, which opens the decay channel $\delta\phi\to E_-\bar E_-$. We include the one-loop vacuum and thermal contributions of the leptons in the equilibrium potential $V_{\rm eq}$~\cite{Quiros:1999jp}. Counterterms at $\mu=T_c$ keep $v$ and $m_{\delta\phi}$ at their tree-level values, and $y_Q$ is fixed by requiring the curvature at the origin to vanish at $T_c$.

\medskip
\noindent\textit{Evolution of the order parameter.}
As $\bar\phi$ evolves, the lepton masses change and their number densities lag behind their equilibrium values, which damps the motion of $\bar\phi$~\cite{Banerjee:2025qyg}. To obtain the evolution of $\bar\phi$ shown in the upper panel of Fig.~\ref{fig:plasma}, we solve the coupled equations
\begin{gather}
\ddot{\bar\phi}+3H\dot{\bar\phi}
+\partial_{\bar\phi}V_{\rm eq}
+\sum_i m_i\frac{\partial m_i}{\partial\bar\phi}
\langle E_i^{-1}\rangle_w
\big(n_i-n_i^{\rm eq}\big)=0,
\label{app:roll}\\
\dot n_i+3Hn_i=-\Gamma_i(n_i-n_i^{\rm eq}),
\qquad
\Gamma_i=
2n^{\rm MB}_{i,\rm part}
\langle\sigma v_{\rm rel}\rangle_{\rm ann}
+\frac{\epsilon^2|m_i|}{16\pi}
\frac{K_1(|m_i|/T)}{K_2(|m_i|/T)}.
\label{app:relax}
\end{gather}
Here $E_i=\sqrt{p^2+m_i^2}$ and $\langle\cdots\rangle_w$ denotes a momentum average with weight $w_i=f_i^{\rm eq}(1-f_i^{\rm eq})$. The first term in $\Gamma_i$ accounts for pair annihilation and the second for decays and inverse decays. The number densities $n_i$ include antiparticles, while $n^{\rm MB}_{i,\rm part}$ is the Maxwell--Boltzmann equilibrium density of particles alone. We include annihilation into two hypercharge gauge bosons $B$ and into Standard Model particles through an $s$-channel $B$. We take $\alpha_Y=0.014$ and regulate the collinear logarithm in the $BB$ channel with a thermal mass $0.185T$.

\medskip
\noindent\textit{Particle production.}
We start at $T_R=1.007T_c$ with $\bar\phi_R=0.0434v$ and $\dot{\bar\phi}_R=0$, in a plasma of thermal leptons with few $\delta\phi$ quanta. At reheating, we match $X_k$ and $X_k'$ to the positive-frequency modes of a minimally coupled scalar in de Sitter space, taking $H_{\rm inf}=H_R$ and $m_{\chi,R}=g|\bar\phi_R|=8.56H_R$. Since the population of $\delta\phi$ quanta stays small during the roll, we neglect their contribution to the thermal mass of $\chi$ and solve Eq.~\eqref{eq:mode} with $\omega_k^2=k^2+a^2g^2\bar\phi^2$.

We count particles at the first maximum of $\bar\phi$ and at late times using a second-order adiabatic basis,
\begin{equation}
W_k=\omega_k-\frac{\omega_k''}{4\omega_k^2}
+\frac{3\omega_k'^2}{8\omega_k^3},
\qquad
|\beta_k|^2=\frac{1}{2W_k}
\left|X_k'+\left(iW_k+\frac{W_k'}{2W_k}\right)X_k\right|^2.
\label{app:count}
\end{equation}
Integrating the spectra shown in the lower panel of Fig.~\ref{fig:plasma} over $0<k<22k_*$, we find $a^3n_\chi=0.219\,C(0)k_*^3$ at the first maximum of $\bar\phi$ ($k_*\tau=5.41$, $T=0.888T_c$) and $a^3n_\chi=0.248\,C(0)k_*^3$ at late times ($k_*\tau=280$). 

\medskip
\noindent\textit{Relic abundance.}
Lepton annihilation and the decay of the condensate and $\delta\phi$ quanta increase the comoving entropy by factors of $1.0010$ and $1.0026$, respectively. After dilution, the rolling field contributes $0.4261$~eV to $\rho_\chi/s$ and freeze-in, predominantly through $E_-\bar E_-\to\chi\chi$, contributes an additional $0.0084$~eV. This gives $\rho_\chi/s\simeq0.4345$~eV, corresponding to $\Omega_\chi h^2\simeq0.12$. The population present at the first maximum accounts
for $0.3772$~eV, or $90\%$ of the final abundance.

\end{document}